# Automated derivation of FAIR cyber risk scenarios through ontology mapping

**Taeoh Hong** BlueTeamK

## Abstract

We describe AZOWL, a cyber risk analysis platform that uses a three-layer ontology to derive scenarios under the Factor Analysis of Information Risk (FAIR) taxonomy. We trace omissions from organizational findings through public incident retrieval and final effect selection. In a retrospective replay of 26 incidents, the original screen retained 25 of 37 recorded effect occurrences. All 12 proprietary losses were excluded before classification. Requiring earlier incident years for both comparison records and input reconstruction left 11 cases without a donor. The other 15 cases retained all 15 of their recorded occurrences. The resulting overall coverage of 15/37 reflects the availability of prior evidence. In a separate temporal sample of 131 incidents, detailed assets changed the mean five-label Brier score by −0.00140 relative to action alone (95% cluster bootstrap interval −0.00522 to +0.00243). In an exploratory ten-profile pilot, effect repeat agreement was 6/10 with direct choice and 10/10 with screening. Full-tuple agreement was 6/10 and 9/10. Model reviews of asset specificity varied with the run and voting rule. The evidence supports tracing exclusions to particular decisions. General predictive and financial benefits remain unestablished.

## 1 Introduction

An inventory may describe a file service, a diagnosis may identify a software weakness, and a public incident may record a loss of confidentiality. Connecting the three requires a judgment about what the service actually does. Interrupting document access and disclosing personal information are both conceivable consequences. They depend on different business facts, require different evidence and would lead an analyst to scope different losses.

The FAIR scenario taxonomy organizes a scenario around a threat, an asset, a method and an effect (TAME) [1]. Guidance on risk identification likewise connects assets and adverse events to consequences [2]. An analyst still has to decide how information moves between the finding, the incident data and the resulting scenario. This paper examines those decisions before frequency or financial magnitude is estimated.

Consider two explanations of a missing loss. An analyst may have looked at the evidence and rejected the loss, or the system may have removed the loss before the analyst saw it. Both yield the same empty output. They require different remedies.

# 2 Related work and research questions

## 2.1 What a risk measure describes

A file service outage can enter a risk assessment as a scenario, a priority rating, an annual event count or a cost. These quantities answer different questions. In Kaplan and Garrick’s formulation [3], the description of a scenario accompanies its likelihood and its consequences. The completeness of the scenario set is itself a source of uncertainty. An estimate for service interruption leaves open the cost of a disclosure that never entered the assessment.

ISO/IEC 27005 [4] places assessment within an ongoing process of risk management. NIST SP 800-30 [5] distinguishes qualitative, semi-quantitative and quantitative assessments. OCTAVE Allegro [6] starts from information assets and develops threat scenarios whose consequences receive relative scores across impact areas. Erdogan and Refsdal [7] show how to translate a CORAS risk model and indicators into qualitative decision rules. These methods help organize decisions even when incident rates are unavailable. Cox [8] shows how coarse risk matrices can compress large differences and even reverse rankings.

**Table 1. Questions and units in a cyber risk assessment**

| Measure | Question | Output and reference population |
| --- | --- | --- |
| **CVSS v4.0 [9]** | How severe is the vulnerability under the stated metrics? | A severity score on a 0–10 scale |
| **EPSS [10]** | Will exploitation of this CVE be observed in the wild in the next 30 days? | A probability for a published CVE |
| **Exposure profile [11]** | How does local evidence change the likelihood indicator? | A bounded score for an organization and observation period |
| **FAIR scenario [1]** | Who could affect which asset, by what method and with what effect? | A structured account of a possible loss |
| **FAIR risk factors [12]** | How often could this loss occur and how large could it be? | Events per period and a distribution of loss per event |
| **AZOWL retrieval** | Which effects have enough support to reach the analyst? | A candidate set with counts in a selected incident population |

The rows describe different targets. A common numerical scale would obscure differences in the event, population and observation period.

The distinction also matters for terminology. A vulnerability in our input is a documented technical weakness. FAIR v3.0 defines susceptibility as the conditional probability that a threat event results in a loss event [12]. A weakness record alone provides no estimate of that probability.

## 2.2 From scenario selection to financial loss

### Choosing the event and estimating its probability

Thevaratnam and Rezaeifar [13] start from potential losses, map system hazards to adversary tactics and update threat probabilities as intelligence arrives. Their proof of concept uses simulated vulnerabilities. The FABRICS framework [14] uses business impact analysis to select scenarios affecting critical processes. At an insurer, more than 20 experts assessed data breaches and operational downtime. The authors used Bayesian fault trees and Monte Carlo simulation to estimate scenario probabilities and assessed associated costs. These studies illustrate how the definition of the event determines which observations or judgments enter the model.

### Choosing the unit of observation

Malavasi et al. [15] model event frequency and the severity of individual losses using reported cyber events. Zängerle and Schiereck [16] examine company years and estimate the probability of a loss year and the amount conditional on a loss. The distinction matters when several incidents affect one organization. A year with three incidents counts once in a binary annual model and three times in an event count.

Let $N$ be the number of loss events in a year, $X_j$ the cost of event $j$ and $L$ the annual aggregate loss. Set $L$ to zero in a year without events. If all costs have the same finite mean and are independent of the count, we obtain

$$L = X_1 + \ldots + X_n \quad \text{when } N = n, \qquad E[L] = E[N] \times E[X_1].$$

An incident repository supplies no observation time for organizations that never reported an event. A database of affected firms alone cannot establish the annual frequency for a particular inventory.

### Choosing the decision criterion

Bouveret [17] models aggregate financial sector losses and reports the mean, value at risk and expected shortfall. A loss quantile locates a threshold for a chosen horizon and confidence level. Expected shortfall averages the corresponding upper tail. Orlando [18] discusses cyber value at risk in investment decisions. Awiszus et al. [19] explain why dependence and shared shocks matter in cyber insurance. Summing the costs of several overlapping scenarios can count a single disruption more than once.

The Gordon–Loeb investment model [20] asks how much to spend on protection, given potential losses and how spending changes breach probability. Such a decision also requires evidence about control effectiveness. Our evaluation stops at the choice of effects that would enter a loss model.

## 2.3 Automating the path from evidence to scenarios

### Knowledge models and incident classifications

Välja et al. [21] standardized inputs for automated threat modeling across three environments. Phillips et al. [22] developed knowledge-based risk assessment for cyber-physical systems. Otahara et al. [23] used business operations as analytical assets in reusable threat templates. OnToRisk [24] infers potential risks to business functions through application dependencies. Landeck et al. [25] match container evidence to predefined operating contexts, link adversary techniques and compute risk ratings. These approaches establish precedents for both automated identification and context-sensitive assessment.

The Vocabulary for Event Recording and Incident Sharing (VERIS) classifies actors, actions, assets and affected attributes [26]. Its community database (VCDB) contains public incident disclosures [27]. Goh et al. [28] predict breach outcomes from incident categories. Samancı et al. [29] classify breach types in 935 disclosed financial sector incidents. In either use of incident records the target depends on what is disclosed. Sangari et al. [30] compare claims and public reports and find that reporting varies with firm size, incident type and industry. A missing consequence can reflect the disclosure process.

### Existing FAIR applications

Xin et al. [31] provide a particularly close precedent. CYREM-ORM links structured threat intelligence to organizational assets, FAIR factors and cost categories. It screens relevant scenarios and estimates financial losses. The authors evaluate a historical reconstruction and two organizational cases. Nwafor et al. [32] combine FAIR and XGBoost to predict expected loss, using 3,000 synthetic incidents. In practice, RiskLens [33] reports using VCDB alongside other sources to simulate FAIR scenarios for a representative firm. Blum [34] describes lightweight screening to prioritize issues for detailed assessment.

These studies already connect assets, incident evidence or screening to financial analysis. A separate question concerns the fate of an individual effect during that connection. When a scenario omits a disclosure, can a reviewer tell whether the incident population lacked that label, the selection rule excluded it or the analyst declined it after review?

For example, a service interruption and a disclosure can occur in the same incident. A classifier might correctly identify one and still omit the other. A test that credits any match conceals the omission. We therefore compare the recorded effects with the set available before classification and then with the final selections. This separates a limitation of the evidence supplied to the classifier from an error in choosing among the available effects.

## 2.4 Mapping decisions and research questions

### Which evidence travels between layers?

MITRE ATT&CK provides identifiers for adversary behavior [35]. MISP Galaxy represents entities and relationships [36]. The Center for Threat-Informed Defense publishes mappings between ATT&CK and VERIS [37]. An available relation supplies a possible classification. Applying it to a particular asset requires evidence from the finding. A public record that shares an action may describe a different business function or a different population of affected assets.

**Table 2. How studies choose the object of analysis**

| Study | Starting evidence and selection | Output examined |
| --- | --- | --- |
| **FABRICS [14]** | Business impact analysis identifies critical processes at an insurer | Probabilities and costs for a breach and downtime |
| **Landeck et al. [25]** | Deployment evidence selects applicable operating contexts | Contextual risk ratings for container deployments |
| **Samancı et al. [29]** | Incident attributes in a financial sector subset of VCDB | Breach type assigned to a disclosed incident |
| **CYREM-ORM [31]** | Threat intelligence and organizational assets inform scenario screening | Prioritized scenarios with estimated financial losses |
| **AZOWL** | Finding keys identify a comparison group of incidents. Counts govern eligibility. | Recorded effects retained or omitted at each decision |

This comparison concerns the task each study evaluates. Different populations and units prevent a direct comparison of reported scores.

### Research questions

**RQ1 Traceability.** Which asset links and vocabulary projections can be checked in the processed data? Can a valid category path preserve an unsupported interpretation?

**RQ2 Omission and asset sensitivity.** Which effects are lost before retrieval, at screening or during selection? How do asset substitution, repeated classification and the choice of historical evidence affect retention and agreement with later records?

**RQ3 Effect choice.** With the same historical counts, how does restricting the available effects affect repeatability and the specificity of a model’s explanation?

AZOWL retains the original asset and weakness identifiers, the incident categories used in retrieval and the proposed FAIR categories. Our contribution is a procedure for tracing omissions across these layers and paired tests of their consequences for scenario selection. Estimating the financial cost of an omission would require additional evidence about exposure, loss amounts and overlapping events.

# 3 An ontology for scenario derivation

## 3.1 Organizational evidence

The ontology links three descriptions of a potential loss. A finding identifies a weakness affecting a particular asset. An incident classification identifies comparable events. A FAIR scenario describes the threat, the asset at risk, the method of impact and the effect. A link between layers records the basis for moving from one description to the next.

We use a failure row as the unit of analysis. In this study a failure mode is a vulnerability or weakness. A single diagnostic record can describe several weaknesses affecting the same asset. Keeping the rows distinct lets an analyst trace a proposed effect to the finding that motivated it.

An asset can play different roles across the three layers. For example, an inventory entry might identify a particular database. Its VERIS variety groups it with other database servers. The asset at risk in a disclosure scenario might be the information stored there. A common server type alone cannot establish what information the server contains.

**Table 3. Evidence linking a finding to a proposed scenario**

| Layer | Evidence | Question at this layer | What the analyst can trace |
| --- | --- | --- | --- |
| **1 Finding** | Asset and diagnostic evidence | Which weakness concerns this asset? | The finding associated with each failure row |
| **2 Incident** | Public classifications and incident records | Which effects occur in comparable events? | The comparison group, counts and exclusions |
| **3 Scenario** | Finding context and eligible effects | Which effects fit the finding? | The proposed FAIR categories, assumptions and reasons for rejection |

A finding can support more than one scenario. The same recorded incident can also contribute evidence for several effects.

## 3.2 Incident representation

For a failure row $f$, the projection $q(f) = (a, u, t)$ describes an asset variety $a$, an incident action $u$ and an actor type $t$ in VERIS. The action describes what the incident record reports. The method in a FAIR scenario describes how the asset could be affected. Similarly, an actor type can narrow the comparison population without identifying a particular threat actor.

Public mappings can link a method to several incident actions or to none. The input audit counts these alternatives and checks whether repeated asset classifications agree. The public incident replay begins with reconstructed action and actor inputs (Section 4.3). Its results therefore concern the decisions that follow projection.

## 3.3 Historical comparisons in the replay

We fixed the comparison protocol for the replay. For a given action variety, we used the most specific grouping with at least 30 incidents, considering the asset variety, its broader family and then all assets. If none qualified or the action variety was missing, the comparison used asset family and action category.

For comparison group $c$, let $N(c)$ count distinct incidents and $n(c,e)$ count those with recorded effect $e$. The total $D(c)$ sums $n(c,e)$ over the indicators in Appendix B. One incident can carry several effects. The research screen returned no candidates when $D(c)$ was zero. Otherwise we used the following rule.

$$\text{Eligible}(c) = \{e \mid N(c) \geq 30,\ n(c,e) \geq 10,\ n(c,e) / D(c) \geq 0.05\}$$

At the selected resolution, the replay compared records by asset, action and actor (AMT), then by asset and action (AM), then by action alone (M). The first available group with at least one eligible effect supplied the entire candidate set. The share $n/D$ measures the fraction of recorded labels attributable to an effect. Section 5.4 tests the incident proportion $n/N$ instead.

### 3.4 Constructing a FAIR statement

The third layer expresses a scenario as a threat (T), an asset (A), a method of impact (M) and an effect (E). Each axis has ten categories. A finding may support several effects or remain unresolved. We distinguish the effects that reached this layer from those selected for a scenario.

For a retrospective record $i$, let $Y_i$ denote its observed effects, $C_i$ the eligible set and $S_i$ the selected set. When the last layer is constrained to $S_i \subseteq C_i$, the observed omissions can be partitioned exactly.

$$|Y_i \setminus S_i| = |Y_i \setminus C_i| + |(Y_i \cap C_i) \setminus S_i|$$

For cases that reach retrieval, the first term counts exclusions from the candidate set. The second counts eligible effects omitted during classification, including holds. Section 5.4 counts all recorded labels in cases without a donor separately as omissions before retrieval.

### 3.5 Worked example of an excluded effect

In one asset and action group, 37 incidents carried 74 labels. Eight incidents recorded proprietary data loss. Its share of 10.8% exceeded the 5% threshold, but eight fell short of the minimum count of ten. Other effects qualified, so this group supplied the candidate set.

The action-only group contained 24 proprietary loss labels among 163 occurrences. Using it to recover the missing effect would change the comparison population.

# 4 Data and study design

We used four analyses to examine different decisions. The incident replay also supplied the profiles for a matched model comparison. The temporal analysis used separate historical and later snapshots. Repeated uses of an incident are linked observations.

**Table 4. Units of analysis and measured outcomes**

| Analysis | Unit | Held fixed | Measured |
| --- | --- | --- | --- |
| **Input audit** | 6 asset and finding pairs, public catalogs | Inventory codes, diagnostic links | Linkage, consistency and mapping ambiguity |
| **Incident replay** | 26 incidents in 9 CVE groups, including 21 with multiple assets | Weakness and projected action and actor within each incident | Omissions in all 26, asset substitutions in 21, repeat agreement |
| **Temporal study** | 131 primary incidents and 200 additional incidents | Historical snapshot and recorded action | Error and hit counts for later recorded indicators |
| **Model comparison** | 10 profiles from the 26 incidents | Evidence and historical counts | Effect, rationale and repeatability. Appendix C examines earlier multi-effect outputs. |

## 4.1 Asset records and knowledge sources

The study team reports that the six research inventory entries were processed from real asset information. These entries retained asset roles, criticality and confidentiality, integrity and availability ratings. The team paired them with six constructed vulnerability findings. We could verify the supplied rows and their links, but had no access to the original inventory for comparison.

## 4.2 Public incident replay

Of 10,591 VCDB records, 941 listed Common Vulnerabilities and Exposures (CVE) identifiers in structured action fields. We retained the 42 with one distinct CVE to avoid assigning a shared outcome to one of several vulnerabilities. One recurring combination accounted for 747 of the 899 exclusions. A single identifier still cannot establish causation.

Of the 42 records, 35 carried at least one of five evaluation indicators. Of these, 28 also had usable asset, action and actor fields. Two Codex sessions classified 17 reduced profiles covering those 28 cases using recorded asset roles, actor attributes, motives and impact indicators. They saw neither identifiers nor predictions. Both withheld a threat category on two cases where affiliation was unclear. Restriction to the remaining 26 may favor easier cases.

We used National Vulnerability Database (NVD) classifications [38] and Common Weakness Enumeration (CWE) descriptions [39]. Appendix B defines the five primary indicators and two additional proxies.

## 4.3 Reconstructing action and actor inputs

A donor is an incident that supplies a possible action and actor for another case. We grouped records transitively by shared incident or master identifiers, normalized references, campaigns and structured CVEs. For each target we excluded its CVE and connected component from the donor pool.

Among all 42 single-CVE incidents, 32 had usable asset, action and actor fields. For each we enumerated the cross-product of asset variety, action category and variety, and actor scope and variety. Eligible tuples required a technical asset (server, user device, network, terminal or embedded) and an actor that mapped to a FAIR threat category. This left 28 potential donor records across 13 CVEs before target exclusion. They included four records without an evaluation label. The donor and target filters therefore selected different sets of 28.

We preferred donor CVEs sharing at least one exact numeric CWE identifier with the target. Otherwise we minimized Hamming distance over three NVD impact indicators for confidentiality, integrity and availability. Each indicator was one for a recorded impact other than NONE and zero for NONE or missing. We preferred CVSS 3.1, then 3.0, then 2, favoring a primary assessment within each version. These features came from vulnerability metadata. Three target CVE groups (14 incidents) used a shared CWE and six (12 incidents) used the distance rule.

We ranked whole tuples by distinct supporting CVEs and then distinct supporting records, both descending. Ties used the smallest SHA-256 digest of the UTF-8 tuple serialized by Python’s json.dumps with sorted keys, default separators and ensure_ascii=False. We kept the winning action and actor and substituted each eligible target asset in source order, sorting varieties within an entry and discarding duplicates.

## 4.4 Comparison population and replay

We excluded every component containing a structured CVE or a CVE mention anywhere in the record. The resulting 9,609 records can postdate the targets. This conservative exclusion can also remove relevant examples. Section 5.4 tests both choices separately.

The replay used test identifiers and projected categories in place of operational approvals. The classifier received the asset family and role, action family, actor type, weakness and candidate evidence. We evaluated two archived sets of model outputs. An adapter supplied the evidence and category paths used for validation and grouping. This design tests the stages after projection.

# 5 Traceability and sensitivity results

## 5.1 Verified links and unresolved interpretations

All six processed assets linked to their constructed findings by asset code. Four received the same nonempty VERIS variety in all three rounds. For two of the four, the normalized asset description varied even though the assigned variety remained stable. Table 5a uses study labels for the six entries.

**Table 5a. VERIS asset varieties across three classification rounds**

| Study label | First round | Second round | Third round |
| --- | --- | --- | --- |
| **A01** | S - Database | S - Database | S - Database |
| **A02** | S - Web application | Held | Held |
| **A03** | Held | Held | Held |
| **A04** | S - Directory | S - Directory | S - Directory |
| **A05** | S - Backup | S - Backup | S - Backup |
| **A06** | S - Mail | S - Mail | S - Mail |

Of 197 public threat profiles, 196 had an identifier, name and description. The 181 with direct technique links referred to 584 distinct methods. In the AZOWL table, 514 were available. Filtering the CTID relations against VERIS yielded one action candidate for 193, multiple for 146 and none for 175. Thus 321 required further reasoning or review. This counts vocabulary relations, leaving case-specific relevance unresolved.

## 5.2 Asset substitution and repeat agreement

For 21 incidents in seven CVE groups, we counted a change if any two eligible assets differed. Effect comparisons used completed outputs and kept all 21 incidents in the denominator. We recorded transitions to a hold separately.

**Table 5b. Incidents with a change when the asset varied**

| Comparison | First replay | Repeat |
| --- | ---: | ---: |
| **Population evidence or distribution** | 19 / 21 | 19 / 21 |
| **Eligible effect set** | 12 / 21 | 12 / 21 |
| **Impact method among completed outputs** | 0 / 21 | 0 / 21 |
| **Effect set among completed outputs** | 14 / 21 | 12 / 21 |
| **Both a completed output and a hold** | 0 / 21 | 1 / 21 |
| **CVE groups with a change in selected effects** | 3 / 7 | 2 / 7 |
| **Effect changes outside the largest CVE group** | 3 / 10 | 1 / 10 |

The same 11 incidents in one group changed in both replays. None of the other ten changed in both. A category can contribute to several rows.

## 5.3 Where effects disappeared

### Holding the asset fixed

We compared the selected effect sets for each of 60 incident–asset combinations across the two archived runs. We counted a hold as an empty set. The effects agreed for 54/60, including 51/55 combinations from multi-asset incidents. Of 57 pairs completed twice, 54 agreed. With only the first eligible asset, agreement was 23/26. These comparisons reuse cases and model outputs. They measure repeatability without providing independent trials.

Three of the 14 cross-asset changes in the first replay occurred despite identical eligible sets across assets. None of the 12 changes in the repeat had that property. Thus a change in the final scenario can reflect the classifier’s response to context or variation between runs even when the screening decision stays fixed.

**Table 5c. Omission counts for the first eligible asset in each of 26 incidents**

| Recorded effect | Observed | Eligible | Selected 1 | Selected 2 |
| --- | ---: | ---: | ---: | ---: |
| **Information privacy loss** | 25 | 25 | 25 | 22 |
| **Proprietary data loss** | 12 | 0 | 0 | 0 |
| **Other three indicators combined** | 0 | 0 | 0 | 0 |
| **All recorded occurrences** | 37 | 25 | 25 | 22 |

Eligible and selected columns count intersections with recorded labels. No positive examples were available for interruption, fraud or reputation damage. The table does not measure false positives.

The first replay retained 25/37 recorded labels (67.6%). The screen had excluded all 12 proprietary losses. Eleven failed the same count rule in Section 3.5. The other selected population contained no recorded proprietary loss. Only privacy loss remained observable for a test of downstream recall. Three holds across two CVE groups in the repeat reduced final retention to 22/37 (59.5%). The 67.6% ceiling applies to these candidates and this asset choice.

### Structural consistency

The validator rejected all 26 mismatches in the upstream asset key and all 26 missing asset paths. In each replay, replacing a final asset category and its path with the first alphabetically different valid category passed all 26 checks despite unchanged supporting evidence. The check detects broken links but leaves unsupported interpretations possible.

## 5.4 Sensitivity to time and population selection

For a post hoc check, we rebuilt the candidate screen for each target and asset using the same research code and thresholds as in the original replay. Rebuilding the original comparison populations reproduced all 60 candidate sets and their tiers. We then varied two choices. We allowed unrelated CVE records back into the comparison pool, and we limited incident years to years strictly before the target. We excluded the target component and any component that mentioned its CVE. The last row of Table 5d also restricts donor selection to earlier years. No downstream model was run on the new sets.

**Table 5d. Availability of recorded effects under alternative historical rules**

| Comparison pool and donor rule | No donor | Empty set | Retained | Changed |
| --- | ---: | ---: | ---: | ---: |
| **All years, exclude all CVEs** | 0 | 0 | 25 / 37 | 12 / 21 |
| **All years, allow unrelated CVEs** | 0 | 0 | 25 / 37 | 11 / 21 |
| **Prior years, exclude all CVEs** | 0 | 11 | 15 / 37 | 8 / 21 |
| **Prior years, allow unrelated CVEs** | 0 | 11 | 15 / 37 | 8 / 21 |
| **Prior years, unrelated CVEs and prior donors only** | 11 | 0 | 15 / 37 | 6 / 10 |

The first four rows hold the original donor inputs fixed. Empty sets count first-asset queries returning no candidates. Retained counts recorded occurrences for the first asset, assigning zero to cases without donors. Changed counts multi-asset cases with differing candidate sets among cases with donors.

Restoring unrelated CVEs in the all-year pool changed 22 of 26 first-asset sets. Each gained cyber extortion. Only one changed within the five evaluation categories. The original count of 25 retained occurrences therefore conceals substantial changes outside the scoring vocabulary.

With earlier donors required, the eleven incidents from 2009 had no eligible donor. Their 22 recorded effects were lost before retrieval. For the other 15 incidents, the projected action or actor changed in six. All 15 recorded effects in those cases survived screening, including one proprietary loss. Conditional retention of 15/15 and overall retention of 15/37 (40.5%) describe different populations. The first four rows permit later donor information. Even the last row uses a later data snapshot and retrospectively available vulnerability metadata.

Replacing the share denominator $D$ with $N$ changed neither tier nor candidate set in any of 266 correlated asset queries across the five rows. This check leaves the population and minimum count requirements in place. It cannot establish equivalence of the rules in other data.

# 6 Asset detail in a temporal evaluation

## 6.1 Selection, prediction and comparison

We froze 8,249 confirmed VCDB incidents from November 2019 after excluding nine duplicate-identifier records. A later snapshot yielded 1,770 confirmed incidents dated 2020–2025. Removing 155 duplicate-identifier records and one linked to the historical data left 1,614.

For the primary analysis, 294 records involved a variety consistently assigned in Table 5a. Of these, 228 had usable actions. Requiring one asset variety, one action variety and one action category left 117 database and 14 mail records. No directory or backup cases remained. Without restricting asset types, 1,283 records had usable keys and 331 satisfied the same three uniqueness requirements. The 200 additional cases represented 18 varieties, including 127 web applications, 22 file servers and 18 documents.

Only asset and action entered prediction. The asset model used their finest sufficiently populated combination. The family comparator omitted asset variety. The action comparator omitted the asset entirely. At the first population with at least 30 records we estimated each effect’s prevalence as $n/N$. For ranking we additionally required ten observations and a 5% share of label occurrences. Ties used alphabetical effect keys. The fixed baseline divided each unconditional historical label count by 8,249 (Appendix B).

**Table 6a. Mean five-label Brier score and top-ranked hits**

| Inputs | Brier 131 | Hits 124 | Brier 331 | Hits 262 |
| --- | ---: | ---: | ---: | ---: |
| **Asset variety and action** | 0.04993 | 117 | 0.06550 | 246 |
| **Asset family and action** | 0.04909 | 117 | 0.07448 | 246 |
| **Action alone** | 0.05132 | 117 | 0.07390 | 246 |
| **Fixed historical rates** | 0.05290 | 117 | 0.06340 | 243 |

The score averages squared errors over all records and five binary indicators. A hit requires the first-ranked effect to match a recorded indicator. Hit denominators omit records without a positive target label.

**Table 6b. Resolution actually used to estimate prevalence**

| Asset and action resolution | Primary 131 | Added 200 | All 331 |
| --- | ---: | ---: | ---: |
| **Asset variety and action variety** | 129 | 127 | 256 |
| **Asset family and action variety** | 2 | 65 | 67 |
| **Asset family and action category** | 0 | 6 | 6 |
| **Action variety alone** | 0 | 2 | 2 |

Only two primary cases required a coarser resolution. Despite the use of detailed asset keys, action alone and asset detail hit exactly the same individual records in each sample.

## 6.2 How the reference group changes the result

We linked records transitively by shared incident or master identifiers, references, campaigns or identical normalized descriptions of at least 32 characters. The primary and added subsets had 130 and 168 disjoint source groups. For each of 5,000 replicates we sampled as many groups as observed, with replacement, carrying all paired record errors together. Percentile intervals use the mean difference over the sampled records. Negative values favor detailed assets.

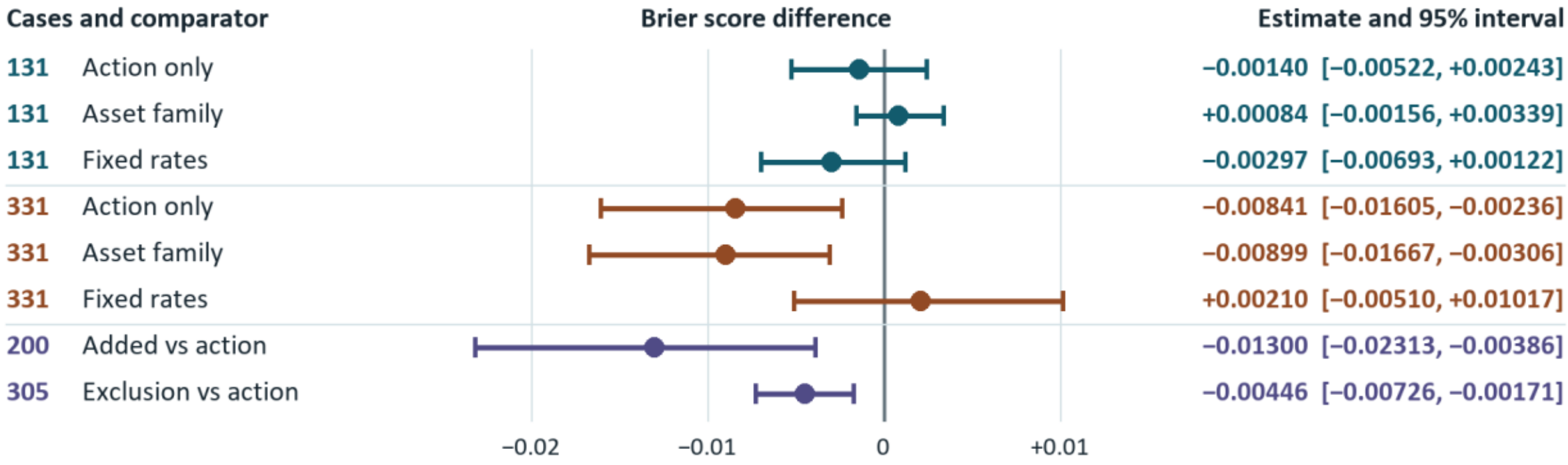

**Figure 1. Mean Brier score with asset detail minus each comparator, with 95% intervals**

The 331 cases include the primary 131. The added 200 and largest-group exclusion checks were exploratory. Point estimates use unrounded errors. Fixed denotes unconditional historical prevalences.

In the primary sample the difference from action alone was −0.00140 (95% interval −0.00522 to +0.00243). The privacy indicator accounted for most of the decrease. Error rose slightly for proprietary loss. The other three indicators had no positive records (Appendix B). In the broader sample the difference from action alone was −0.00841 (−0.01605 to −0.00236). Fixed rates gave the lowest mean error. Neither sample separated asset detail reliably from the fixed rates.

### 6.3 Which records account for the lower error?

The 200 additions had 62 records without a positive target indicator (31.0%), compared with 7/131 (5.3%) in the primary sample. Web applications accounted for 56 of those 62. Among all additions the mean difference from action alone was −0.01300. The 62 records contributed −0.013705 to that average and the remaining 138 contributed +0.000705.

Among the 138 with any positive indicator, the difference was +0.00102 (−0.00102 to +0.00321). Across all 262 labeled records it was −0.00139 (−0.00335 to +0.00055). These outcome-defined subsets help explain the average. They cannot serve as independent prospective tests. An unrecorded effect may have occurred.

The largest source group comprised 26 additional records, all without a positive target indicator. Removing it left 305 records and 297 groups. The difference from action alone remained negative. Against the fixed baseline it was −0.00177 (−0.00623 to +0.00252).

# 7 A matched comparison of effect selection

## 7.1 What the intervention changed

We used the first eligible technical asset in each of the 26 incidents. Ten distinct evidence profiles remained after collapsing identical inputs. The profiles covered nine vulnerability groups. One profile represented 11 incidents. To isolate the choice of effects, we supplied both model conditions with the same detailed asset variety, weakness description, projected action family, proxy actor type, selected cohort level, incident count and counts for all ten effects. The earlier multi-asset replay supplied a coarser asset representation and allowed several effects.

**Direct choice.** The model could select any effect in the ten-category catalog. **Screened choice.** The model received the eligible subset from Section 3.3 and could only select an effect in that subset. The earlier retrieval and vocabulary mappings were common to both conditions. The paired comparison therefore tests the incremental value of the eligibility rule within an existing evidence pipeline.

Each condition requested one TAME tuple and a brief conditional explanation, with abstention permitted. We used two runs per condition, one separate model context per ten-profile batch. We matched order and codes within each run pair and varied both across runs. The model did not receive the incident outcomes or previous decisions. The investigators had examined the cohort before designing the comparison, making the exercise exploratory.

**Table 7. Single effect selection from identical historical evidence**

| Measure | Direct 1 | Screen 1 | Direct 2 | Screen 2 |
| --- | ---: | ---: | ---: | ---: |
| **Completed profiles of 10** | 10 | 10 | 10 | 10 |
| **Effects outside the eligible set** | 5 | 0 | 1 | 0 |
| **Privacy loss choices of 10** | 4 | 9 | 8 | 9 |
| **Recorded hits of 26, five labels** | 6 | 14 | 13 | 14 |
| **Recorded hits of 26, seven labels** | 17 | 25 | 24 | 25 |

An effect outside the evaluation vocabulary cannot score a hit. A constant privacy choice hits 25 of 26 records under either vocabulary.

## 7.2 Why the comparison depends on outcome coding

All four batches selected post-breach security incidents for the largest profile. This effect lies outside the five-label outcome set. An expanded check adds cyber extortion and a post-breach proxy based on recorded software installation or altered behavior. That proxy credits the same 11 records in every batch. It cannot establish the timing of a second incident. The difference between conditions shrank from eight records in the first run to one in the repeat. For the five labels, giving each vulnerability group equal weight yielded hit rates of 33.3% and 77.8% in run one and 66.7% and 77.8% in run two, respectively.

## 7.3 Repeatability and semantic review

The direct condition repeated its effect for six profiles and its entire tuple for six. The screened condition repeated its effect for ten and its tuple for nine. Eight profiles allowed only privacy loss and post-breach incidents. One allowed only privacy loss and one allowed four effects. Restricting the output space makes repeated choices easier. Repeat agreement alone cannot establish that an explanation depends on its asset.

We presented the 20 first-run outputs to three new model contexts. Each context received the same evidence and scenario texts in a different random order under new identifiers. The presentation concealed condition labels and screening decisions. Reviewers assessed mechanism support, the effect link, reliance on a specific asset function and unsupported factual assertions. A conditional assumption was permissible if identified as such. Simply naming the asset did not count as specificity.

Defensibility required a supported mechanism and effect with no invented fact. For joint success the same reviewer also required asset specificity. We used two of three votes per output. Model judges may share systematic errors with generators [40].

**Table 8. Blinded model review of the first run**

| Majority judgment | Direct | Screened | Both |
|---|---:|---:|---:|
| **Mechanism supported** | 10 | 10 | 10 |
| **Effect supported** | 10 | 9 | 9 |
| **Unsupported fact asserted** | 0 | 0 | 0 |
| **Defensible and asset-specific** | 4 | 2 | 2 |

Each column has ten possible profiles. The last column counts profiles satisfying the criterion under both conditions. In the last row, six profiles passed neither condition.

## 7.4 A file service illustrates the difference

For one file service, 22 of 35 comparable incidents carried a privacy indicator and only one carried business interruption. The direct explanation linked a service outage to employees losing access to shared documents. The screened explanation made privacy loss conditional on the files containing personal data. Both were judged defensible. All three reviews found the first explanation specific to the service, compared with one for the second.

The same file service received a privacy label in the second direct run. The two first-run profiles that passed only under direct choice shared a single vulnerability group. A single narrative can illustrate how the rubric works, but it cannot establish a stable preference between methods. We report the entire set of paired decisions in Appendix A.

## 7.5 A second review with the pairs separated

The original reviewers saw both versions of each profile in the same batch. Even with concealed labels, reviewers could have recognized the pairs and inferred which alternative was constrained. The two generations also converged. Direct and screened choices matched on five of ten effects in run 1 and nine of ten in run 2. All four profiles judged defensible and asset-specific under direct choice in the first review (P02, P05, P07 and P09) moved from interruption to privacy loss in run 2.

We therefore conducted an exploratory reassessment of all 40 archived outputs. We preserved the original rubric and split the material into three randomized blocks of four fresh model contexts. In each block, each context received one version of each of the ten profiles. Each text appeared once per block, giving it three ratings. No context saw two versions of a profile. Random identifiers hid the condition and generation run. The packets omitted earlier judgments, incident outcomes and eligibility flags. We held the text fixed and did not regenerate scenarios.

**Table 9. Separate-context review of the archived direct and screened explanations**

| Profiles meeting each criterion | Direct 1 | Screen 1 | Direct 2 | Screen 2 |
| --- | ---: | ---: | ---: | ---: |
| **Mechanism supported** | 10 | 9 | 9 | 10 |
| **Effect supported** | 9 | 9 | 10 | 9 |
| **Defensible** | 9 | 9 | 9 | 9 |
| **Defensible and asset-specific** | 4 | 2 | 4 | 3 |
| **All three agreed on joint support** | 4 | 0 | 2 | 3 |

Denominators are ten profiles. A majority requires two reviewers to endorse all relevant criteria in their own judgment. The last row requires three. Table 8 and Table 9 use separate ratings of the same first-run texts.

The new first-run majorities identified the same four direct and two screened profiles as the initial review. In run 2 the direct and screened sets shared only P09, even though their effect labels agreed on nine profiles. With unanimous support required, the numerical ordering reversed in run 2. Across the 40 outputs all reviewers agreed on the binary joint judgment for 34, including unanimous failures. Appendix C gives the votes.

Splitting the pairs limits one source of information leakage. Each context still evaluates ten different profiles. Shared model tendencies, batch order and constrained choices remain plausible explanations for the observed differences.

# 8 Discussion

## 8.1 Which loss reached the analyst?

The clearest finding is that the same omission can have different causes. In the original replay, eleven cases lost a proprietary effect when the count fell below ten. With strictly earlier donors, those cases lacked the inputs needed to issue the query. Relaxing a count requirement could change the first outcome. It could do nothing for the second. A reviewer needs the stage and the evidence behind the decision as well as the final list.

For the history in Section 3.5, eight proprietary loss indicators account for 8/74 (10.8%) of the label occurrences and appear in 8/37 (21.6%) of the incidents. Neither denominator measures organizational exposure time. Expected annual loss still requires a local event rate and a cost model [12]. An excluded effect may warrant separate review if the asset owner confirms that the service handles proprietary information. The experiments did not test such an override.

## 8.2 What does the asset contribute?

The classification system often found a different comparison group when we changed the asset. Outside one repeated vulnerability group, none of the final cross-asset differences recurred in both replays. Even with an unchanged asset, the classifier sometimes selected different effects. These facts limit how far we can attribute output changes to asset identity alone.

The temporal analysis also separates ranking from estimated proportions. Detailed keys survived for 129 of 131 primary records. The near-zero difference from action alone therefore cannot be explained by pervasive fallback. In the added sample, smaller errors on records without a positive outcome accounted for the aggregate improvement. A system that assigns lower probabilities in these cases may fit the recorded data better without identifying a single additional positive event.

## 8.3 Implications for a FAIR assessment

A pre-assessment tool should retain the requested and resolved keys, the available comparison population and the evidence needed to reconsider a rejected effect. The archived multi-effect exercise in Appendix C further shows how asking for the first plausible interpretation can yield different judgments from showing an explanation with explicit assumptions. Those tasks and panels differed, so the contrast cannot identify a causal effect of showing an explanation.

An analyst could compare two review interfaces under a fixed time budget. One presents selected scenarios. The other also shows omissions and their causes. Independent practitioners should define admissible mechanisms before they see the model outputs, then record grounded effects recovered and unsupported additions.

## 9 Limitations and implications for replication

**Input and time.** Processed asset records and constructed diagnoses test linkage. The replay uses projected inputs and test identifiers. It does not validate operational decisions from new diagnoses. Selection on a single CVE, at least one positive indicator and a resolved threat limits generalization. The all-year pool allows later evidence. Earlier-year restrictions still allow retrospective revisions to VCDB and NVD. They also leave eleven cases without a donor.

**Dependence and coverage.** The 26 records represent nine vulnerability groups. Repeated uses of one scenario or source do not create independent evidence. Reporting varies by industry and event type [27], [30]. Only privacy and proprietary losses had positive indicators in the replay and the primary temporal analysis. A missing label may reflect incomplete disclosure. Event-level indicators cannot identify which of several assets experienced the effect.

**Exploratory comparisons.** The broader 331 cases include the 131 primary cases. Removing the largest source group reduced the estimated difference from action alone to −0.00446 (95% interval −0.00726 to −0.00171). Subgroup analyses, alternative denominators, timing restrictions and the second semantic review were post hoc. Intervals describe resampling variation without multiplicity adjustment.

**Model dependence.** The two runs changed order and codes together. Each generation processed ten profiles, so one choice could influence the next. The first review exposed paired evidence. Separating pairs in the follow-up still left batch effects and possible model-family bias. Forcing one effect makes interruption and disclosure compete even when both are plausible. The earlier multi-effect replay allowed both. No independent practitioners adjudicated these outputs.

## 10 Conclusion

AZOWL records how an organizational finding leads to candidate FAIR losses. In the original replay all 12 recorded proprietary losses were missing before classification. Requiring earlier donors moved most of these omissions further upstream. The practical contribution is the ability to identify which decision would need to change, even when identical final omissions have different causes.

The restricted pilot repeated its effect choices more often. The size and direction of the specificity contrast depended on the run and voting rule. The primary temporal study provided little evidence of a predictive gain. Independent assessment of the complete workflow is needed before claiming better organization-specific scenarios or improved financial estimates.

# Appendix A Paired outcomes and reproducibility

**Table A1. Individual profiles in the matched comparison**

| ID | Asset | n | Level | D1 | S1 | D2 | S2 | Joint D / S |
|---|---|---:|---|---:|---:|---:|---:|---:|
| **P01** | Web app | 11 | AM | P | P | P | P | 0 / 0 |
| **P02** | File | 2 | AMT | B | I | I | I | 3 / 1 |
| **P03** | File | 3 | AMT | I | I | I | I | 0 / 0 |
| **P04** | Laptop | 1 | M | I | I | I | I | 0 / 0 |
| **P05** | Web app | 2 | AMT | B | I | I | I | 3 / 0 |
| **P06** | File | 2 | AMT | I | I | I | I | 0 / 0 |
| **P07** | Web app | 2 | AMT | B | I | I | I | 3 / 3 |
| **P08** | Proxy | 1 | AMT | I | I | I | I | 0 / 0 |
| **P09** | Database | 1 | AM | B | I | I | I | 3 / 3 |
| **P10** | Web app | 1 | AMT | B | I | B | I | 0 / 0 |

D denotes direct choice and S screened choice. The number denotes the run. B is business interruption, I information privacy loss and P post-breach security incidents. The final column gives first-run joint votes out of three for D and S. The 26 incidents supply ten profiles. P02 and P05 share a vulnerability group.

## Data and code availability

Appendices A–C report the paired decisions, outcome counts and reviewer votes. Table A2 identifies the public sources used in the study. The preprint does not distribute the underlying records, prompts, archived judgments or scoring scripts. The application, organizational inventory and approval records remain private. The public snapshots alone cannot reproduce the full analysis.

**Table A2. Public data snapshots used in the study**

| Resource | Version or snapshot identifier |
|---|---|
| **VCDB historical** | 9c5f1fe066cfe39d7f89d36430ce13fe56f46591 |
| **VCDB later** | dd01d10395c30aaf9b7ebd61ee7e4283994466d3 |
| **MISP Galaxy** | 5dd66ef55f407bfc87c3cc1b67a16e1f5094d5c0 |
| **CTID mappings** | 69c2e8e00661c965a757d59428b7cf2de5a74523 |

## Use of language models

Codex sessions assisted with drafting, analysis, generation and evaluation. The archived reference, replay, pilot and first reviews did not log verifiable model IDs or decoding settings. The new split review used GPT-6-based Codex sessions with inherited defaults. Exact serving snapshots and equivalence across tasks cannot be established. Google Deep Review provided automated feedback on the preceding draft. No human rating is implied.

# Appendix B Outcome measurement

## B.1 Recorded indicators and scope of evaluation

The primary analysis used five indicators derived from VERIS incident records (Table B1). We counted each effect at most once per incident within a comparison group, even if several observations supported it. Different effects could occur in the same incident. The counts measure recorded outcomes and depend on what the source reports.

**Table B1. Five primary outcomes used to evaluate the replay and temporal study**

| Study outcome | Evidence in the incident record |
| --- | --- |
| **Information privacy loss** | Exposure of personal, medical or payment information, or credentials |
| **Proprietary data loss** | Exposure of secrets, internal information or source code |
| **Business interruption** | Service interruption or degradation |
| **Financial fraud** | A fraudulent transaction |
| **Reputation damage** | Defacement, used as a proxy for reputational harm |

The expanded analysis used two further proxies. Recorded software installation or behavior change counted toward post-breach security incidents, although neither establishes a later event. Recorded ransomware or extortion counted toward cyber extortion. That action can also influence which incidents enter the comparison group.

Across the ten possible effect categories, seven had observable indicators in this study. Only those seven could contribute to D in Section 3.3. The other three had no measurement rule and contributed structural zeros. Those zeros tell us nothing about the underlying risk. The five primary indicators alone enter the Brier score in Section 6.

**Table B2. Historical prevalence numerators and observed positive indicators**

| Indicator | History (8,249) | Primary (131) | Added (200) |
| --- | ---: | ---: | ---: |
| **Information privacy loss** | 5,941 | 117 | 126 |
| **Proprietary data loss** | 558 | 20 | 12 |
| **Business interruption** | 311 | 0 | 8 |
| **Financial fraud** | 243 | 0 | 3 |
| **Reputation damage** | 135 | 0 | 0 |

Fixed rates use the first numeric column divided by 8,249. In the primary sample the respective privacy and proprietary Brier differences from action alone were −0.00867 and +0.00137. Counts overlap across rows.

# Appendix C Profile-level model judgments

## C.1 Archived multi-effect exercise

The earlier exercise used each profile’s first multi-effect replay, before the single-effect pilot. Three Codex contexts independently received the ten reduced evidence profiles without predictions. Each ranked up to two supported labels for T, A and M and rated each available E. We counted a tuple when the same two or more reviewers supported the original T, A and M and at least one common original E. The alternative analysis admitted the second choice on each of T, A and M.

Three different contexts received the original hypothesis and proposed effects with competing category labels. Direct support required evidence for the link without a further material assumption. Conditional support required a specific clue and a plausible stated assumption. Both counted in the first three columns. The fourth allowed direct support only. An unsupported or conflicting link failed the corresponding test. These tasks use different presentations and do not estimate the accuracy of a proposed scenario.

**Table C1. Reviewer votes out of three for each profile and task**

| Profile | First | Top two | Shown | Direct | Split D1 / S1 | Split D2 / S2 |
| --- | ---: | ---: | ---: | ---: | ---: | ---: |
| **P01** | 3 | 3 | 3 | 0 | 0 / 0 | 0 / 0 |
| **P02** | 0 | 3 | 3 | 0 | 3 / 1 | 0 / 1 |
| **P03** | 3 | 3 | 3 | 0 | 0 / 0 | 0 / 3 |
| **P04** | 0 | 2 | 3 | 0 | 0 / 0 | 0 / 0 |
| **P05** | 0 | 3 | 3 | 0 | 3 / 0 | 3 / 0 |
| **P06** | 0 | 0 | 3 | 0 | 0 / 0 | 2 / 0 |
| **P07** | 0 | 0 | 3 | 0 | 3 / 2 | 0 / 3 |
| **P08** | 3 | 3 | 3 | 0 | 0 / 0 | 3 / 0 |
| **P09** | 0 | 3 | 3 | 0 | 3 / 2 | 2 / 3 |
| **P10** | 0 | 0 | 3 | 0 | 0 / 0 | 0 / 0 |

First and Top two hide the proposed scenario. Shown and Direct display it. The last two columns count joint support under the separate-context design of Section 7.5, with votes shown for direct and screened choices. The two tasks have distinct criteria.

First-choice agreement reached two votes on three profiles. Allowing alternatives raised it to seven. With explanations shown, all ten met the conditional-inclusive criterion. None received two votes under the direct-only rule.

## C.2 Reading the separate-context results

The recheck used 12 contexts, 40 distinct input positions across both runs and conditions, and three ratings per position. Each context saw ten different profiles. Across runs the order of presentation and the generated explanations can both change. The 120 judgments are repeated model assessments of ten profiles.

## References continued

# References continued